%% file: paper.tex
\pdfoutput=1
\documentclass[10pt]{article}
\usepackage[margin=0.78in]{geometry}
\usepackage{amsmath,amssymb,amsthm,mathtools,microtype}
\usepackage[hidelinks]{hyperref}
\usepackage[capitalize,noabbrev]{cleveref}

\newtheorem{theorem}{Theorem}[section]

\newtheorem{lemma}[theorem]{Lemma}
\newtheorem{proposition}[theorem]{Proposition}
\theoremstyle{remark}

\input{macros.tex}

\title{Separators for Mixed Ball and Sphere Graphs}
\author{Jack Spalding-Jamieson, Frederick Stock}
\date{}

\begin{document}

\maketitle

\begin{abstract}
\input{abstract.tex}

\end{abstract}

\input{body.tex}

\section{Acknowledgements}
\label{sec:acknowledgements}
\input{acknowledgements.tex}

\bibliographystyle{plain}
\bibliography{references}

\end{document}

%% file: macros.tex
\usepackage{enumitem}
\usepackage{graphicx}
\usepackage{todonotes}
\usepackage{xcolor}
\usepackage{tikz}
\usepackage[skins,breakable]{tcolorbox}
\usetikzlibrary{calc}

\definecolor{introfiguregeom}{HTML}{4F8FB8}
\definecolor{introfiguregraph}{HTML}{263746}
\definecolor{introfigurewarm}{HTML}{F8F4EC}
\definecolor{introfigurelight}{HTML}{FBFAF7}
\definecolor{figuresphere}{HTML}{F3F7FA}
\definecolor{algorithmframe}{HTML}{4F7FA0}
\definecolor{algorithmback}{HTML}{F1F7FA}

\theoremstyle{definition}
\newtheorem{algorithm}{Algorithm}
\tcolorboxenvironment{algorithm}{
  enhanced,
  breakable,
  colback=algorithmback,
  colframe=algorithmframe,
  boxrule=0.8pt,
  arc=2mm,
  left=1.5mm,
  right=1.5mm,
  top=1mm,
  bottom=1mm,
  before skip=1em,
  after skip=1em
}
\crefname{theorem}{Theorem}{Theorems}
\crefname{corollary}{Corollary}{Corollaries}
\crefname{lemma}{Lemma}{Lemmas}
\crefname{proposition}{Proposition}{Propositions}
\crefname{algorithm}{Algorithm}{Algorithms}
\crefname{remark}{Remark}{Remarks}

\NewDocumentEnvironment{restatabletheorem}{m +b}{%
  \expandafter\gdef\csname restatement:#1\endcsname{#2}%
  \begin{theorem}\label{#1}#2\end{theorem}%
}{}
\newcommand{\restatetheorem}[1]{%
  \begingroup
  \renewcommand{\thetheorem}{\protect\ref*{#1}}%
  \def\theHtheorem{restated.#1}%
  \begin{theorem}\csname restatement:#1\endcsname\end{theorem}%
  \endgroup
  \addtocounter{theorem}{-1}%
}

\newcommand{\RR}{\mathbb R}
\newcommand{\Sphere}{\mathbb S}
\newcommand{\sep}{\operatorname{sep}}
\newcommand{\area}{\operatorname{area}}
\newcommand{\E}{\mathbb E}
\newcommand{\Prb}{\mathbb P}
\newcommand{\1}{\mathbf 1}
\newcommand{\defn}[1]{\emph{#1}}
\newcommand{\act}{\operatorname{act}}
\newcommand{\prio}{\operatorname{prio}}

%% file: abstract.tex
For any dimension $d$, we show that the intersection graph of a set of balls and spheres in $\RR^d$ admits a $2/3$-balanced vertex separator of size $O(\sqrt{d}m^{1/d}n^{1-2/d})$,
and that such a separator can be found in expected linear time
when the adjacency lists are given together with the geometric representation.
The size of these separators is optimal up to a constant factor, even for non-constant $d$.
This improves the dependence on $d$ in a very recent result of Fox and Tidor
from exponential to $\sqrt d$,
and gives a single algorithm for balls, spheres, and mixtures of both.

%% file: body.tex
\section{Introduction}
\label{sec:introduction}
\input{intro.tex}

\section{Algorithm}
\label{sec:algorithm}
\input{algorithm.tex}

\section{M\"obius Transformation}
\label{sec:transformation}
\input{transform.tex}

\section{Construction of \texorpdfstring{$I$ and $D$}{I and D}}
\label{sec:samples}

\input{samplesID.tex}

\section{Correctness}
\label{sec:correctness}

\input{correctness.tex}

\section{Lower Bounds}
\label{sec:lower-bounds}
\input{lowerbounds.tex}

%% file: intro.tex
Separators are pieces of a graph whose removal breaks the graph into components
that are all substantially smaller than the original graph.
They are a basic tool in divide-and-conquer algorithms,
dynamic programming,
nested dissection,
and many other families of results in theoretical computer science~\cite{separatorsbook}.
Formally,
let $G=(V,E)$ be a graph with $n$ vertices.
For $1/2\leq\beta<1$,
a set $Z\subseteq V$ is a \defn{$\beta$-balanced vertex separator}
if every connected component of $G-Z$ has at most $\beta n$ vertices.
Typically, the primary focus is on $\beta=2/3$.
We call such a separator a \defn{balanced vertex separator}.
Small balanced vertex separators are known to exist for a wide variety of graph classes.
Most notably, the planar separator theorem states that
every $n$-vertex planar graph has a balanced vertex separator of size
$O(\sqrt n)$~\cite{lipton1979separator}.

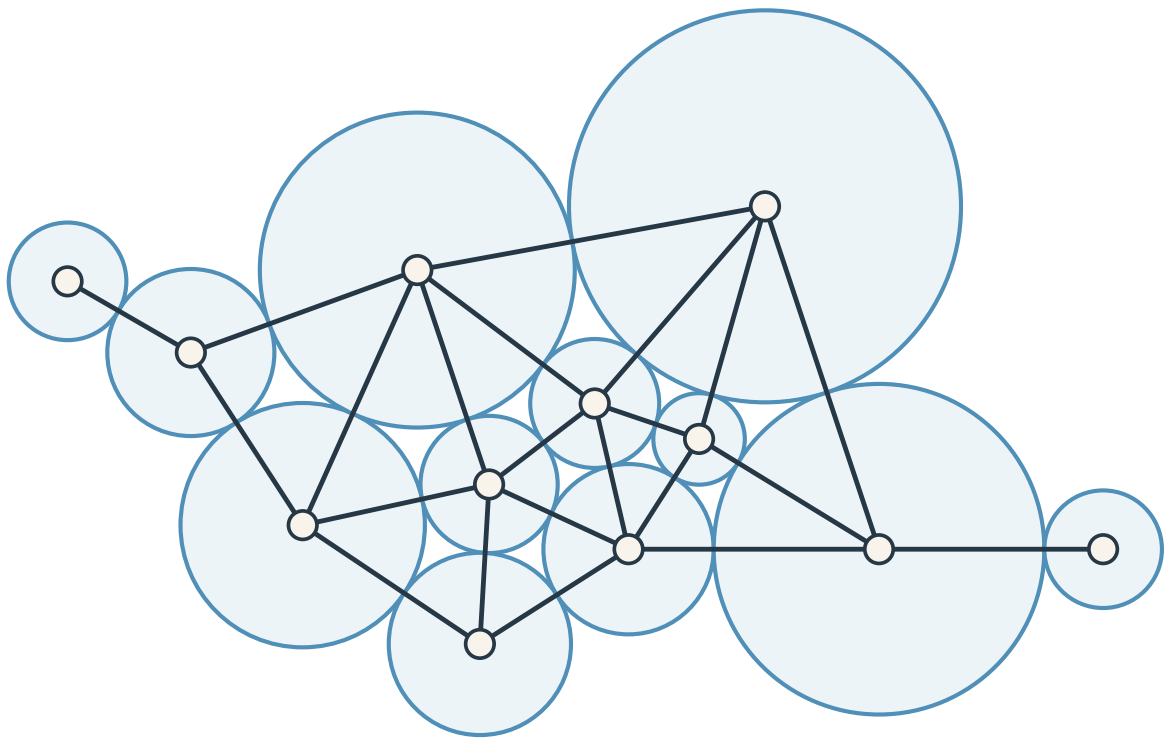
\begin{figure}[htbp]
\centering
\resizebox{0.44\linewidth}{!}{%
\input{figures/circle-packing-tikz.tex}%
}
\caption{A circle-packing representation of a planar graph.}
\label{fig:circle-packing}
\end{figure}

A \defn{geometric intersection graph} is a graph
whose vertices are given by geometric objects,
and whose edges are given by pairs of objects that intersect.
This captures a number of other graph classes.
For instance, every planar graph
is equal to the geometric intersection graph of
a set of interior-disjoint disks in the plane~\cite{koebe1936kontaktprobleme,andreev1970convex,thurston1979geometry}.
See \cref{fig:circle-packing}.

Some of the best-studied classes of geometric intersection graphs include
\defn{$d$-dimensional ball graphs}
and
\defn{$d$-dimensional sphere graphs},
that is, intersection graphs of balls and of spheres in $\RR^d$.
See \cref{fig:ball-graph,fig:sphere-graph} for $2$-dimensional examples.
\begin{figure}[htbp]
\centering
\begin{minipage}[t]{0.40\linewidth}
\vspace{0pt}
\centering
\begin{minipage}[c][5.2cm][c]{\linewidth}
\centering
\resizebox{0.78\linewidth}{!}{%
\input{figures/ball-graph-2d-tikz.tex}%
}
\end{minipage}
\caption{A ball graph in $\RR^2$.}
\label{fig:ball-graph}
\end{minipage}\hfill
\begin{minipage}[t]{0.56\linewidth}
\vspace{0pt}
\centering
\begin{minipage}[c][5.2cm][c]{\linewidth}
\centering
\begin{minipage}[c]{0.55\linewidth}
\centering
\resizebox{\linewidth}{!}{%
\input{figures/sphere-representation-2d-tikz.tex}%
}
\end{minipage}\hfill
\begin{minipage}[c]{0.41\linewidth}
\centering
\resizebox{\linewidth}{!}{%
\input{figures/sphere-graph-2d-tikz.tex}%
}
\end{minipage}
\end{minipage}
\caption{A sphere graph in $\RR^2$.}
\label{fig:sphere-graph}
\end{minipage}
\end{figure}
It has long been known that $d$-dimensional ball graphs
admit small separators when the balls have bounded \defn{ply}.
That is, any point in $\RR^d$ intersects at most a globally bounded number of balls.
In particular, it is known that $d$-dimensional ball graphs of ply $k$ with $n$ vertices
admit balanced vertex separators of size
$O(dk^{1/d}n^{1-1/d})$~\cite{miller1997separators}.%
\footnote{Their separator is $(d+1)/(d+2)$-balanced.
The stated $2/3$-balanced bound follows by applying their result $O(d)$ times.}
This result was recently improved to separators of size
$O(\sqrt{d}k^{1/d}n^{1-1/d})$~\cite{spaldingjamieson2025reweightedspectralpartitioningworks}.
However, for both results, this caveat of bounded ply is quite restrictive,
and excludes plenty of very well-behaved ball graphs, such as sparse ones.

Small separators for any kind of $d$-dimensional sphere graph have remained much more elusive.
In 2025, it was shown that sphere graphs excluding a small biclique as a subgraph
admit small separators~\cite{davies2025strongly}.
However, this class is also quite restrictive.

Very recently, a breakthrough result by Fox and Tidor showed that \emph{sparse} ball and sphere graphs
\emph{both} admit balanced vertex separators, of sizes
$O(5^dm^{1/d}n^{1-2/d})$
and
$O(4^dm^{1/d}n^{1-2/d})$
respectively~\cite{fox2026separators}.%
\footnote{Their proofs first give $(1-5^{-d})$-balance for balls
and $(1-\Theta(4^{-d}))$-balance for spheres,
and then reduce to $2/3$-balance.}
These results leave several natural questions open:
\begin{itemize}
  \item Their algorithms and proofs are distinct for ball and sphere graphs. Can they be unified?
    Notably, their algorithm for sphere graphs handles several cases separately, which is a likely place to start.
  \item The sizes of the separators achieved are optimal for \emph{fixed} $d$. 
    But the factors of $5^d$ and $4^d$ in the separator sizes are large and likely suboptimal in general.
  \item Their algorithm for ball graphs has a linear runtime (for fixed $d$),
    but their algorithm for sphere graphs runs in quadratic time.
    Is linear time achievable for both?
    A unified linear-time algorithm will need a new approach.
\end{itemize}

We present a single algorithm for \defn{$d$-dimensional mixed ball-sphere graphs},
that is, geometric intersection graphs in which the objects are some combination
of balls and spheres in $\RR^d$.
This answers the above questions:
the same algorithm handles balls, spheres, and mixtures of both;
the separator size depends on $d$ only through a factor of $\sqrt d$;
and the algorithm runs in linear time once the intersection graph is given.

Our algorithm grew out of a spectral approach
and is loosely related to one presented by Kwok, Lau, and
Tung~\cite{kwok2025cheeger} for rounding a semidefinite program (SDP).
In particular,
the ball-only separator size bound can be derived with techniques very
similar to theirs.
Much of the intuition for this comes from a later derivation
by Spalding-Jamieson for bounded-ply ball-intersection
graphs~\cite{spaldingjamieson2025reweightedspectralpartitioningworks}.
Kwok, Lau, and Tung essentially use a $d$-dimensional optimization problem
(which is an SDP if $d=n$),
which, as Spalding-Jamieson observed,
is factor-$2$ equivalent to another problem
whose variables can be seen as representing a ball-intersection graph.
Then, their rounding step in this view essentially
finds a separator for this ball-intersection graph
by randomly projecting the centers of the balls
onto a line,
followed by a thresholding step to achieve a sparse vertex cut whose size
depends on the value of the SDP.
This same argument can be used to obtain separators for
bounded-ply ball-intersection graphs \emph{directly},
not just through a solution to the optimization problem.
As in our work,
doing this requires a M\"obius transformation.

Our work extends this general approach in four ways:
First, unlike the previous works, we give fast algorithms for each step,
including the necessary M\"obius transformation and the threshold rounding.
Second, we are not limited to the bounded-ply case.
Third, we further extend to spheres.
Fourth, we do not obtain sparse vertex cuts,
but rather obtain balanced separators directly.
Perhaps more importantly,
we frame all of our work as direct geometric steps,
so no understanding of SDPs is necessary.

For a mixed ball-sphere graph $G$, denote
\[
 \sep(G):=
 \sqrt d
 \left(
   \sum_{v\in V(G)}(1+\deg_G(v))^{1/(d-1)}
 \right)^{(d-1)/d}.
\]
Our main result is the following.

\begin{theorem}
\label{thm:main}
Let $G$ be an $n$-vertex,
$m$-edge mixed ball-sphere graph in $\RR^d$.
There is a Las Vegas algorithm that finds a $2/3$-balanced vertex separator
of size
\[
O(\sep(G))
\]
in expected $O(dn+m)$ time.
\end{theorem}
Our algorithm directly finds a $3/4$-balanced separator,
and the stated $2/3$-balance follows from a standard reduction
(see, e.g., \cite[Lemma~2.5]{fox2026separators}).
We assume throughout that $G$ is connected and $d\geq2$.
We work in the real RAM model with randomization,
and the input consists of the geometric representation and the adjacency
lists of $G$.

By H\"older's inequality,
\begin{equation}
 \sep(G)=O\left(\sqrt d\,m^{1/d}n^{1-2/d}\right),
 \label{eq:simple-bound}
\end{equation}
so the algorithm of \cref{thm:main} finds a balanced separator of size
$O(\sqrt d\,m^{1/d}n^{1-2/d})$ in expected $O(dn+m)$ time.

Fox and Tidor showed that their bound is tight when $d$ is fixed.
Our bound remains tight even when $d$ grows:
none of the factors in \eqref{eq:simple-bound} can be asymptotically reduced,
even when all balls and spheres have equal radius.

\begin{restatabletheorem}{thm:lower-bound}
There is a universal constant $c>0$ such that,
for every $d\geq2$,
there are arbitrarily large $n$-vertex,
$m$-edge graphs $G$ with both equal-radius ball and equal-radius sphere
representations in $\RR^d$ for which every $2/3$-balanced vertex separator
$Z$ satisfies
\[
 |Z|\geq c\sep(G)
 \qquad\text{and}\qquad
 |Z|\geq c\sqrt d\,m^{1/d}n^{1-2/d}.
\]
\end{restatabletheorem}
In particular,
the factor $\sqrt d$ in \cref{thm:main} and in \eqref{eq:simple-bound} cannot be improved.
We prove \cref{thm:lower-bound} in \cref{sec:lower-bounds}.

\paragraph*{Techniques.}
Our algorithm builds on the random-cut approach of Fox and Tidor.
For ball graphs,
they cut by a random sphere concentric with a smallest ball that contains a
$5^{-d}$ fraction of the centers,
and they bound the expected number of balls meeting the cut by a volume
argument and H\"older's inequality~\cite[Theorem~2.2]{fox2026separators}.
For sphere graphs,
they first remove the spheres of highest degree.
If many spheres are nested around a common point,
they separate using the neighborhood of a median
sphere~\cite[Lemma~3.2]{fox2026separators}.
Otherwise,
they cut by a random concentric sphere and delete the spheres whose
\defn{crossing},
their intersection with the cut,
is short,
together with the neighborhoods of a greedily chosen family of spheres with
long crossings~\cite[Section~3]{fox2026separators}.

We use one cut for balls and spheres alike:
a random great sphere after a M\"obius centering of the compactified input.
Two properties of this cut give the improved dependence on $d$.
First,
the cut is $3/4$-balanced with constant probability.
In contrast,
a cut around a ball containing a $5^{-d}$ fraction of the centers is only
guaranteed to be $(1-5^{-d})$-balanced,
and reaching $2/3$-balance from such cuts requires repeating them on the order
of $5^d$ times~\cite[Lemma~2.5]{fox2026separators}.
Second,
a uniformly random great sphere meets a cap of radius $r$ with probability
at most $2\sqrt d\,r$ (\cref{lem:geom}).
Summing this bound over the objects gives the factor $\sqrt d$ in $\sep(G)$.
Like Fox and Tidor,
we delete each sphere whose intersection with the great sphere is short,
together with the neighborhoods of some spheres whose intersections are long.
Unlike them,
we need no separate case for nested spheres.
We test the spheres with long intersections in order of decreasing size.
By the time an inner sphere is tested,
the sphere around it has already cut it off from a large part of the input,
so it is not selected.
This uniform treatment uses more machinery:
matrix scaling to compute the centering,
VC sampling to transfer balance from a sample to the input,
and a randomized minimum spanning forest algorithm to test all candidate
spheres in linear time.

Our algorithm takes as input the adjacency lists of $G$ together with the geometric
representation,
and then runs in expected linear time.
Fox and Tidor start from the centers and radii.
Their algorithm for ball graphs runs in randomized linear
time~\cite[Theorem~5.1]{fox2026separators}.
For sphere graphs,
they first compute all intersecting and all nested pairs of spheres in
quadratic time~\cite[Theorem~5.2]{fox2026separators}.
Assuming only geometric input,
we can likewise compute the adjacency lists in $O(dn^2)$ time.
However, the running times of their algorithms grow exponentially with $d$,
while ours grows only linearly.

%% file: figures/circle-packing-tikz.tex
\begin{tikzpicture}[line cap=round,line join=round]
  \coordinate (v1) at (0.0000,0.0000);
  \coordinate (v2) at (1.9166,0.0000);
  \coordinate (v3) at (-3.3496,1.5051);
  \coordinate (v4) at (1.0442,2.6238);
  \coordinate (v5) at (-2.4936,0.1840);
  \coordinate (v6) at (-1.6166,2.1361);
  \coordinate (v7) at (-0.2590,1.1153);
  \coordinate (v8) at (-1.0672,0.4955);
  \coordinate (v9) at (-1.1377,-0.7248);
  \coordinate (v10) at (0.5396,0.8439);
  \coordinate (v11) at (3.6316,0.0000);
  \coordinate (v12) at (-4.2930,2.0498);

  \foreach \i/\r in {
    1/0.6516,
    2/1.2650,
    3/0.6393,
    4/1.5000,
    5/0.9350,
    6/1.2051,
    7/0.4934,
    8/0.5250,
    9/0.6973,
    10/0.3500,
    11/0.4500,
    12/0.4500
  }{
    \filldraw[
      fill=introfiguregeom!10,
      draw=introfiguregeom,
      line width=0.9pt
    ] (v\i) circle (\r);
  }

  \draw[
    introfiguregraph,
    line width=1.05pt
  ]
    (v1)--(v2)
    (v1)--(v7)
    (v1)--(v8)
    (v1)--(v9)
    (v1)--(v10)
    (v2)--(v4)
    (v2)--(v10)
    (v2)--(v11)
    (v3)--(v5)
    (v3)--(v6)
    (v3)--(v12)
    (v4)--(v6)
    (v4)--(v7)
    (v4)--(v10)
    (v5)--(v6)
    (v5)--(v8)
    (v5)--(v9)
    (v6)--(v7)
    (v6)--(v8)
    (v7)--(v8)
    (v7)--(v10)
    (v8)--(v9);

  \foreach \i in {1,...,12}{
    \node[
      circle,
      fill=introfigurewarm,
      draw=introfiguregraph,
      line width=.8pt,
      minimum size=6.2pt,
      inner sep=0pt
    ] at (v\i) {};
  }
\end{tikzpicture}

%% file: figures/ball-graph-2d-tikz.tex
\begin{tikzpicture}[line cap=round,line join=round]
  \coordinate (v1) at (-2.39439, 0.14031);
  \coordinate (v2) at ( 0.22165, 0.85615);
  \coordinate (v3) at (-1.12539,-1.45920);
  \coordinate (v4) at (-0.92553, 1.67395);
  \coordinate (v5) at ( 1.75570,-0.23497);
  \coordinate (v6) at ( 0.53725,-0.45928);
  \coordinate (v7) at ( 0.80500,-1.95491);
  \coordinate (v8) at ( 1.12572, 1.43795);

  \foreach \i/\r in {
    1/1.07389,
    2/1.00000,
    3/1.04787,
    4/1.12969,
    5/1.02005,
    6/1.05129,
    7/1.02516,
    8/1.01510
  }{
    \fill[introfiguregeom!18] (v\i) circle (\r);
  }

  \foreach \i/\r in {
    1/1.07389,
    2/1.00000,
    3/1.04787,
    4/1.12969,
    5/1.02005,
    6/1.05129,
    7/1.02516,
    8/1.01510
  }{
    \draw[
      introfiguregeom,
      line width=.95pt
    ] (v\i) circle (\r);
  }

  \tikzset{
    introgedge/.style={
      introfiguregraph,
      line width=1.05pt,
      preaction={
        draw=white,
        line width=2.35pt
      }
    }
  }

  \draw[introgedge]
    (v1)--(v3)
    (v1)--(v4)
    (v2)--(v4)
    (v2)--(v5)
    (v2)--(v6)
    (v2)--(v8)
    (v3)--(v6)
    (v3)--(v7)
    (v4)--(v8)
    (v5)--(v6)
    (v5)--(v7)
    (v5)--(v8)
    (v6)--(v7)
    (v6)--(v8);

  \foreach \i in {1,...,8}{
    \node[
      circle,
      fill=introfigurelight,
      draw=introfiguregraph,
      line width=.9pt,
      minimum size=8.8pt,
      inner sep=0pt
    ] at (v\i) {};
  }
\end{tikzpicture}

%% file: figures/sphere-representation-2d-tikz.tex
\begin{tikzpicture}[line cap=round,line join=round]
  \coordinate (ca) at (0.92534,1.99143);
  \coordinate (cb) at (2.02355,0.91406);
  \coordinate (cc) at (3.71383,2.10681);
  \coordinate (cd) at (4.49462,3.12969);
  \coordinate (ce) at (0.80418,3.56584);
  \coordinate (cf) at (1.70557,1.08758);
  \coordinate (cg) at (5.66498,1.42883);
  \coordinate (ch) at (4.19328,2.27559);
  \coordinate (ci) at (5.30000,3.80000);

  \foreach \v/\r in {
    ca/1.30434,
    cb/0.94766,
    cc/1.45285,
    cd/0.88299,
    ce/1.37061,
    cf/1.58141,
    cg/1.47003,
    ch/0.33464,
    ci/0.38000
  }{
    \draw[
      introfiguregeom,
      line width=1.05pt
    ] (\v) circle (\r);
  }

  \tikzset{
    introslabel/.style={
      circle,
      fill=white,
      draw=none,
      inner sep=1.15pt,
      font=\footnotesize\itshape,
      text=introfiguregraph
    }
  }

  \node[introslabel] at ($(ca)+(180:1.30434)$) {$a$};
  \node[introslabel] at ($(cb)+(-70:0.94766)$) {$b$};
  \node[introslabel] at ($(cc)+(150:1.45285)$) {$c$};
  \node[introslabel] at ($(cd)+(105:0.88299)$) {$d$};
  \node[introslabel] at ($(ce)+(135:1.37061)$) {$e$};
  \node[introslabel] at ($(cf)+(-105:1.58141)$) {$f$};
  \node[introslabel] at ($(cg)+(-8:1.47003)$) {$g$};
  \node[
    introslabel,
    inner sep=.75pt,
    font=\scriptsize\itshape
  ] at ($(ch)+(185:0.33464)$) {$h$};
  \node[
    introslabel,
    inner sep=.85pt,
    font=\scriptsize\itshape
  ] at ($(ci)+(35:0.38000)$) {$i$};
\end{tikzpicture}

%% file: figures/sphere-graph-2d-tikz.tex
\begin{tikzpicture}[
  line cap=round,
  line join=round,
  scale=1.15
]
  \coordinate (a) at (0.80,1.93);
  \coordinate (b) at (1.94,0.54);
  \coordinate (c) at (3.43,1.87);
  \coordinate (d) at (4.49,3.38);
  \coordinate (e) at (0.82,3.55);
  \coordinate (f) at (1.90,1.54);
  \coordinate (g) at (5.64,1.39);
  \coordinate (h) at (4.44,2.26);
  \coordinate (i) at (5.37,3.84);

  \draw[
    introfiguregraph,
    line width=1.0pt
  ]
    (a)--(b)
    (a)--(e)
    (a)--(f)
    (b)--(c)
    (c)--(d)
    (c)--(f)
    (c)--(g)
    (d)--(g)
    (d)--(h)
    (d)--(i)
    (e)--(f)
    (g)--(h);

  \foreach \v/\lab in {
    a/a,
    b/b,
    c/c,
    d/d,
    e/e,
    f/f,
    g/g,
    h/h,
    i/i
  }{
    \node[
      circle,
      fill=introfiguregeom!12,
      draw=introfiguregraph,
      line width=.75pt,
      minimum size=17pt,
      inner sep=0pt,
      font=\small\itshape,
      text=introfiguregraph
    ] at (\v) {$\lab$};
  }
\end{tikzpicture}

%% file: algorithm.tex
We present a five-step Las Vegas algorithm to compute a balanced separator for
an intersection graph of balls and spheres in $\RR^d$.

The input consists of objects $X_v$,
indexed by the vertices $v\in V(G)$,
each of which is a closed ball or a sphere of positive radius in $\RR^d$.
Write $\Sphere^k=\{x\in\RR^{k+1}:\|x\|=1\}$.
A \defn{round sphere} in $\Sphere^k$ is the intersection of $\Sphere^k$ with an
affine hyperplane (a \defn{great sphere} if the hyperplane contains the
origin),
and a \defn{round cap} is the intersection of $\Sphere^k$ with a closed
halfspace.
A cap $C=\{x:\langle a,x\rangle\ge b\}$ with $\|a\|=1$ has \defn{angular radius}
$\theta=\arccos b$,
and we write $r(C)=\sin\theta$ if $\theta\le\pi/2$ and $r(C)=1$ otherwise.
Stereographic projection identifies $\RR^d\cup\{\infty\}$ with $\Sphere^d$
(see \cref{sec:transformation}).
Each ball becomes a round cap and each sphere becomes a round sphere,
and two objects intersect exactly when their images do,
so we use the same name $X_v$ for an object and its image.
We call $v$ a ball or a sphere according to the type of $X_v$.
Finally,
we mark one point in each object,
called its \defn{representative}.

For a great sphere $H\cong\Sphere^{d-1}$ and a sphere $X_v$ meeting
$H$, let $r_H(v)\in[0,1]$ be the Euclidean radius of its crossing $X_v\cap H$.
The crossing is \emph{short} when
\begin{equation}\label{eq:short}
 r_H(v)\le 4\left(\frac{1+\deg_G(v)}{\sep(G)}\right)^{1/(d-1)},
\end{equation}
and \emph{long} otherwise.

We first give an explicit description of our algorithm.
Here $C_0$ and $q$ are universal constants from
\cref{lem:roundcut,lem:center}:
$C_0$ determines the size $\lceil C_0d\rceil$ of the sample from which the
M\"obius centering is computed,
and $q$ is the exponent in the polynomial cost of computing that centering.
The threshold $C_1$ in Step~2 is a sufficiently large absolute constant
(\cref{sec:correctness}),
and the sample size in Step~3 is $s_1:=101$.
There are two restrictions on $s_1$:
Step~3 decides which cap of each sphere is small by a majority vote,
so $s_1$ must be odd,
and \cref{lem:bal-cv} needs $s_1\geq97$.
We take $s_1=101$ to make later arithmetic simple.

\begin{algorithm}\label{alg:one}
If $n\le \lceil C_0d\rceil^q$, return $V(G)$.  Otherwise, repeat the
following trial until it returns:
\begin{enumerate}[leftmargin=2.05em,itemsep=0.35em]
\item Use Lemma~\ref{lem:roundcut} to obtain a
transformed representation and a great sphere $H$.  Reject the trial unless
each strict side of $H$ contains at most $3n/4$ representatives.

\item Let $D$ be the ball caps meeting $H$ together with the spheres whose crossings are short.
Reject if $|D|>C_1\sep(G)$.  Let $I$ be a greedy maximal independent set of
the remaining spheres meeting $H$.

\item Sample $s_1$ vertices with replacement.  For each $v\in I$, of the
two closed caps bounded by the sphere $X_v$ associated with $v$, let $C_v$ be
the one with fewer samples (samples on $X_v$ count for both caps).
Give each $v\in I$ a distinct priority $\prio(v)$, ordered by decreasing angular radius of
$C_v$, breaking ties via initial vertex indices.

\item For each $v\in I$, let $K_v$ be the component containing $v$ in
\begin{equation}\label{eq:Kv}
 G-D-\bigcup_{u\in I:\,\prio(u)>\prio(v)}N_G[u].
\end{equation}
Draw six new vertex samples with replacement and set
\begin{equation}\label{eq:J}
 J:=\{v\in I:\text{all six sampled occurrences belong to }K_v\}.
\end{equation}

\item Set $Z:=D\cup N_G[J]$.  Return $Z$ if $|Z|\le(C_1+1)\sep(G)$ and an exact
component scan verifies $3/4$-balance; otherwise reject the trial.
\end{enumerate}
\end{algorithm}

Figure~\ref{fig:ball-sphere-separator-executions} illustrates the geometric
configuration after the M\"obius transformation for a ball graph and a sphere
graph, together with the separator returned by the algorithm.

\definecolor{figurecut}{RGB}{0,114,178}
\definecolor{figuredirect}{RGB}{213,94,0}
\definecolor{figureselected}{RGB}{204,121,167}
\definecolor{figureneighbor}{RGB}{0,158,115}
\definecolor{figureremaining}{RGB}{32,36,42}
\begin{figure}[htbp]
\centering
\includegraphics[width=0.95\linewidth]{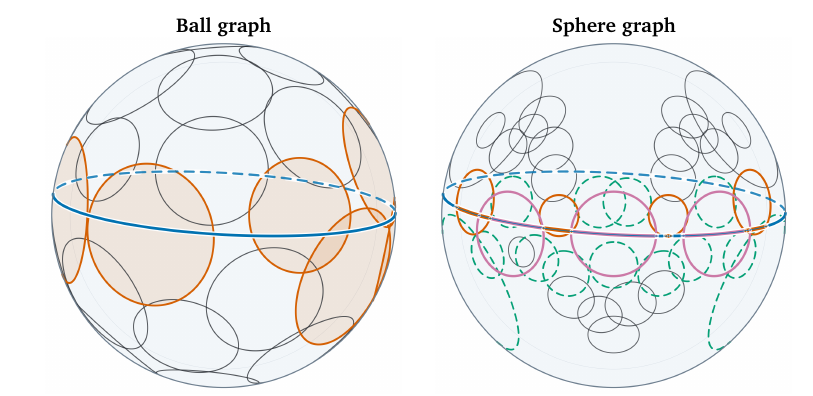}
\par\smallskip
{\fontsize{10}{12}\selectfont
\setlength{\tabcolsep}{3pt}
\begin{tabular}{@{}ccccc@{}}
\raisebox{0.4ex}{\textcolor{figurecut}{\rule{1.4em}{1.2pt}}}\,cut $H$ &
\raisebox{0.4ex}{\textcolor{figuredirect}{\rule{1.4em}{1.2pt}}}\,object in $D$ &
\raisebox{0.4ex}{\textcolor{figureselected}{\rule{1.4em}{1.2pt}}}\,selected sphere &
\raisebox{0.4ex}{\textcolor{figureneighbor}{\rule{1.4em}{1.2pt}}}\,sphere neighbor &
\raisebox{0.4ex}{\textcolor{figureremaining}{\rule{1.4em}{1.2pt}}}\,remaining object
\end{tabular}\par}
\caption{Two executions of the separator algorithm in the compactified
representation, shown for a ball graph and a sphere graph.  The blue great
circle is the cut $H$; the remaining colors indicate how the intersecting
objects are handled by the algorithm.}
\label{fig:ball-sphere-separator-executions}
\end{figure}

In Step~1,
the M\"obius transformation nearly centers a small sample of the
representatives,
so that with constant probability a random great sphere $H$ has at most
$3n/4$ representatives on each side.
The objects crossing $H$ then form a $3/4$-balanced separator,
but usually a large one,
and the remaining steps extract a small separating set from them.
In Step~2,
the crossing balls and the spheres with short crossings form a set $D$ that
is small on average,
and $I$ is a maximal independent set of the remaining crossing spheres,
all of which have long crossings.
For each sphere $v\in I$,
the sample in Step~3 identifies a side $C_v$ that contains few
representatives.
Ordering the spheres by decreasing angular radius of $C_v$ prevents two nested
spheres from both being selected,
so the selected spheres are pairwise disjoint.
With constant probability,
the six samples in Step~4 select every sphere whose component $K_v$ has more
than $3n/4$ vertices and no sphere whose component has at most $2n/3$.
Step~5 verifies the output,
and a trial succeeds with constant probability,
so the expected number of trials is $O(1)$,
and whenever the algorithm returns,
its output is a $3/4$-balanced separator of size $O(\sep(G))$.

%% file: transform.tex
We now justify the first step of the algorithm:
from a small sample of the representatives,
we compute a M\"obius transformation that nearly centers the sample
(\cref{lem:center}),
and a random great sphere then divides all representatives into two balanced
sides (\cref{lem:roundcut}).

Under stereographic compactification,
a ball with center $c\in\RR^d$ and radius $\rho>0$ becomes
\[
 \{x\in\Sphere^d:\langle a,x\rangle\ge b\},\qquad
 a=(2c,\|c\|^2-\rho^2-1),\quad b=1+\|c\|^2-\rho^2,
\]
after scaling $(a,b)$ so that $\|a\|=1$;
a sphere is defined the same way but with equality instead of inequality.
A M\"obius transformation is a conformal bijection of $\Sphere^d$ that maps
round caps to round caps and round spheres to round spheres,
so it preserves all incidences between objects.
To compute the centering in \cref{lem:center}, we use the following consequence of matrix scaling, due to Linial, Samorodnitsky, and Wigderson~\cite{linial1998deterministic}.  Recall that a nonnegative
matrix has \emph{total support} if it has a positive generalized diagonal and
every positive entry belongs to one; such a diagonal selects one entry from
each row and column.

\begin{proposition}[Linial--Samorodnitsky--Wigderson~\cite{linial1998deterministic}]\label{prop:matrix-scaling}
Let $A$ be a nonnegative $m\times m$ matrix with total support.  For every
$0<\varepsilon<1$, one can compute positive vectors $x,y$ such that
$B=\operatorname{diag}(x)A\operatorname{diag}(y)$ has all row sums equal to one
and, writing $c$ for its vector of column sums,
\[
 \|c-\1\|_2\le\varepsilon.
\]
The computation uses
$O(m^7\log m\log(m/\varepsilon^2))$ arithmetic operations; in particular, it
is polynomial in $m$ whenever $\varepsilon\ge m^{-c}$ for some fixed constant
$c>0$.
\end{proposition}

Cantarella and Schumacher~\cite{cantarella2022computing} compute the
conformal barycenter of points on a sphere,
which is an exact version of the centering in the next lemma.
They do this by a Newton iteration,
and they bound the number of iterations only when the starting point satisfies a
Newton--Kantorovich condition,
which depends on the geometry of the points~\cite[Corollary~3.3]{cantarella2022computing};
the bound grows without limit as this condition becomes tight.
Their variant with a line search converges for every set of at least three
distinct points,
but without a bound on the number of
iterations~\cite[Theorem~5.9]{cantarella2022computing}.
We need a bound that holds for every sample,
and matrix scaling provides one.

\begin{lemma}\label{lem:center}
There is a universal integer $q\ge10$ such that, from $s\ge4$ distinct points $z_1,\ldots,z_s\in\Sphere^d$, one can compute in $O(s^2d+s^q)$ real-RAM operations a M\"obius automorphism $T$ satisfying
\[
 \left\|\frac1s\sum_{i=1}^sT(z_i)\right\|\le10^{-2}.
\]
Applying $T$ to one represented object or point costs $O(d)$ operations.
\end{lemma}

\begin{proof}
Let $\delta=10^{-2}$ and define $M_{ij}=1-\langle z_i,z_j\rangle$.  The
diagonal of $M$ is zero, while every off-diagonal entry is positive.  Moreover,
every off-diagonal entry belongs to a positive generalized diagonal: for any
$i\ne j$, there is a fixed-point-free permutation $\sigma$ with
$\sigma(i)=j$.  Thus $M$ has total support.

Apply Proposition~\ref{prop:matrix-scaling} with
$\varepsilon=\delta s^{-3/2}$.  We obtain positive vectors $x,y$ such that
$B=\operatorname{diag}(x)M\operatorname{diag}(y)$ has row sums one and its
column-sum vector $c$ satisfies $\|c-\1\|_2\le\delta s^{-3/2}$.
Constructing $M$ costs $O(s^2d)$ operations, and the scaling costs
$O(s^{10})$ operations.

We first turn this possibly asymmetric scaling into symmetric weights whose
row sums are all close to one.  Set $\lambda_i=\sqrt{x_iy_i}$ and
$h_i=\sqrt{x_i/y_i}$, and relabel the indices so that
$h_1\le\cdots\le h_s$.  Symmetry of $M$ gives
$B_{ij}/B_{ji}=h_i^2/h_j^2$, so $B_{ij}\le B_{ji}$ whenever $i<j$.
For each $k<s$, consider the first $k$ indices.  The difference between their
total row and column sums is precisely the net contribution of the entries
$B_{ij}$ and $B_{ji}$ with $i\le k<j$.
Because all these contributions have the same sign, summing over $k$ gives
\[
 \sum_{i<j}|B_{ij}-B_{ji}|
 \le \sum_{k<s}\left|\sum_{i\le k}(1-c_i)\right|
 \le s^{3/2}\|c-\1\|_2
 \le\delta.
\]

Now let $A_{ij}:=\lambda_iM_{ij}\lambda_j=\sqrt{B_{ij}B_{ji}}$ and let
$w_i$ be the $i$th row sum of $A$.  As a geometric mean, $A_{ij}$ lies
between $B_{ij}$ and $B_{ji}$,
so the preceding bound and the unit row sums of $B$ give $|w_i-1|\le\delta$.

Next we find a M\"obius transformation $T_z$ with $\sum_iw_iT_z(z_i)=0$.  Define
\[
 \Lambda:=\sum_i\lambda_i,
 \qquad
 z:=\frac1\Lambda\sum_i\lambda_i z_i.
\]
This is a strict convex combination of distinct points of the unit sphere, so
$\|z\|<1$.  If $z=0$, take $T_z$ to be the identity.  Otherwise, put
$\gamma=(1-\|z\|^2)^{-1/2}$ and use the standard ball automorphism
\[
 T_z(x):=
 \frac{x+\bigl((\gamma-1)\langle z,x\rangle/\|z\|^2-\gamma\bigr)z}
      {\gamma(1-\langle z,x\rangle)}.
\]
A direct calculation shows that $T_z$ maps $\Sphere^d$ to itself and that
$T_z^{-1}=T_{-z}$.

The definitions of $w_i$ and $z$ give
$w_i=\Lambda\lambda_i(1-\langle z,z_i\rangle)$,
which cancels the denominator of $T_z(z_i)$ in $\sum_iw_iT_z(z_i)$;
the remaining numerator vanishes because $\sum_i\lambda_i z_i=\Lambda z$.
Since every
$T_z(z_i)$ is a unit vector,
\[
 \left\|\frac1s\sum_iT_z(z_i)\right\|
 =\left\|\frac1s\sum_i(1-w_i)T_z(z_i)\right\|
 \le\frac1s\sum_i|1-w_i|
 \le\delta.
\]

Finally, $T_z$ and $T_z^{-1}$ are linear-fractional maps.  Substituting
$T_z^{-1}$ into the affine equation representing a cap therefore transforms
one object or point using $O(d)$ operations.
\end{proof}

With \cref{lem:center} we can compute a M\"obius transformation. To complete Step~1 of our algorithm, we need to show that a random great sphere $H$ divides the transformed input in a balanced manner.

\begin{lemma}\label{lem:roundcut}
Let $s=\lceil C_0d\rceil$, for a sufficiently large universal $C_0$.  If $n>s^q$, one trial takes $O(dn)$ time and returns, with probability at least $1/10$, a transformed representation and a great sphere $H$ whose two strict sides each contain at most $3n/4$ representatives.  If $n\le s^q$, then $n=O(\sep(G))$.
\end{lemma}

\begin{proof}
Sample an ordered sequence of $s$ vertex representatives independently and uniformly, rejecting repetitions.  Round caps are intersections of $\Sphere^d$ with affine halfspaces in $\RR^{d+1}$, so they have VC dimension at most $d+2$; see also~\cite[Lemma~5.2]{litvak2026minimal}.  Fixed-accuracy VC sampling (for example~\cite{li2001improved}) therefore implies, for large enough $C_0$, that with probability at least $0.99$ the sample approximates the fraction of all representatives in every round cap to additive error at most $1/100$.  This remains true after a sample-dependent M\"obius map, because inverse images of round caps are round caps.  Apply Lemma~\ref{lem:center} to the sample.

Write $z_1,\ldots,z_s$ for the transformed sample and choose a uniform normal $g\in\Sphere^d$.  Let
$K:=|\{i:\langle g,z_i\rangle>0\}|$ be the number of transformed sample points
on the positive side of the great sphere with normal $g$.  If $\theta_{ij}$ is the angle between $z_i$ and $z_j$, a random great sphere separates the pair with probability $\theta_{ij}/\pi$.  The inequality $\theta\ge\tfrac54(1-\cos\theta)$ on $[0,\pi]$ gives
\[
 \E[K(s-K)]
 =\sum_{i<j}\frac{\theta_{ij}}\pi
 \ge\frac5{8\pi}\left(s^2-\left\|\sum_i z_i\right\|^2\right)
 \ge\alpha s^2,
 \qquad
 \alpha:=\frac5{8\pi}\left(1-10^{-4}\right),
\]
where the last step uses $\|s^{-1}\sum_i z_i\|\le10^{-2}$ (\cref{lem:center}).
To verify $\theta\ge\tfrac54(1-\cos\theta)$ on $[0,\pi]$,
let $f(\theta)=\tfrac45\theta-1+\cos\theta$, so $f(0)=0$.
Since $f$ is positive at $\pi$ and at its interior critical points
$\pi/2\pm\arccos(4/5)$, we have $f\ge0$ on $[0,\pi]$.
Let $\beta:=37/50$, so that $\beta+1/100=3/4$ and $\beta(1-\beta)<\alpha$.
Outside $K/s\in[1-\beta,\beta]$ one has $K(s-K)\le\beta(1-\beta)s^2$,
while always $K(s-K)\le s^2/4$,
so $K/s\in[1-\beta,\beta]$ with probability at least
$p_0:=(\alpha-\beta(1-\beta))/(1/4-\beta(1-\beta))>0$.
On this event,
each open hemisphere bounded by $H$ is a cap containing at most a $\beta$
fraction of the sample,
so by the VC-sampling guarantee it contains representatives of at most
$(\beta+1/100)n=3n/4$ input objects.  Since $n>s^q$, a union
bound over pairs of draws bounds the probability of sampling a repeated
representative by
$\binom{s}{2}/n<1/(2s^{q-2})$, which is sufficiently small after increasing
the universal exponent $q$ if necessary.  

Conditional on the sample and $T$,
with probability one $H$ contains no representative,
$T^{-1}(H)$ is a Euclidean sphere rather than a hyperplane,
and $H$ is not an input boundary:
otherwise $g$ is orthogonal to a representative or to $T(\infty)$,
or is one of the finitely many unit normals of input boundaries that are
great spheres.
Combining the $0.99$
probability of the VC-sampling guarantee with the conditional probability
$p_0$ of a balanced cut,
and accounting for repeated samples,
gives a return probability of at least $p_0(0.99-1/(2s^{q-2}))>1/10$
for the chosen $q$, since $p_0>1/9$ by $\pi<22/7$.

The centering and full transformation cost $O(s^2d+s^q+dn)=O(dn)$ when $n>s^q$.  If $n\le s^q$, then
\[
 \sep(G)\ge\sqrt d\,n^{1-1/d},\qquad
\frac n{\sep(G)}\le\frac{s^{q/d}}{\sqrt d}=O(1),
\]
so returning all vertices yields a separator of size $O(\sep(G))$.
\end{proof}

%% file: samplesID.tex
In Step~2 of Algorithm~\ref{alg:one},
the set $D$ collects the crossing balls and the spheres with short crossings.
The geometric estimates below show that $\E|D|=O(\sep(G))$.

\begin{lemma}\label{lem:geom}
For every integer $1\le k\le d$, every cap $C\subseteq\Sphere^k$ satisfies
\begin{equation}\label{eq:area}
 \frac{\area(C)}{\area(\Sphere^k)}\ge\left(\frac{r(C)}4\right)^k.
\end{equation}
If $C\subseteq\Sphere^d$ and $H$ is a uniform great sphere in $\Sphere^d$, then
\begin{enumerate}[label=(\roman*),leftmargin=2em]
\item $\Prb[H\cap C\ne\varnothing]\le2\sqrt d\,r(C)$;
\item for a fixed round sphere $\Gamma$, the probability that $\Gamma\cap H$ is nonempty and has radius at most $a$ is at most $2\sqrt d\,a$.
\end{enumerate}
Consequently, for the set $D$ in Algorithm~\ref{alg:one}, $\E|D|\le16\sep(G)$.
\end{lemma}

\begin{proof}
Inequality \eqref{eq:area} follows from a classical estimate of
Ball~\cite[Lemma~2.3]{ball1997elementary}: a cap in $\Sphere^k$ whose points all
lie within Euclidean distance $\rho\in[0,2]$ of its center has at least a
$\tfrac12(\rho/2)^k$ fraction of the area of $\Sphere^k$.  A cap of angular radius
$\theta$ has $\rho=2\sin(\theta/2)$, and $\rho\ge r(C)$ in every case (as
$2\sin(\theta/2)\ge\sin\theta$ when $\theta\le\pi/2$, and $\rho\ge\sqrt2>1$ otherwise).
Hence the fraction is at least $\tfrac12(r(C)/2)^k\ge(r(C)/4)^k$.

Write $H=\{x\in\Sphere^d:\langle g,x\rangle=0\}$, where $g$ is uniform on
$\Sphere^d$.  For a fixed $z\in\Sphere^d$, the variable $t=\langle g,z\rangle$ has
density
\[
 f(t)=c_d(1-t^2)^{(d-2)/2}\quad\text{on }[-1,1],\qquad
 c_d=\frac{\Gamma\!\left(\frac{d+1}2\right)}{\sqrt\pi\,\Gamma\!\left(\frac d2\right)},
\]
see for example~\cite[Lemma~3.1]{fu2023minimax}.  Since $d\ge2$, $f$ is maximized
at $t=0$, and Wendel's inequality $\Gamma(x+\frac12)\le\sqrt x\,\Gamma(x)$~\cite{wendel1948gamma}
with $x=d/2$ gives
\[
 f(t)\le c_d\le\sqrt{d/(2\pi)}\le\sqrt d\qquad\text{for all }t\in[-1,1].
\]

For (i), let $C$ be centered at $z$.
If $\theta\le\pi/2$, then $H$ meets $C$ only if $|t|\le\sin\theta=r(C)$,
an interval of length $2r(C)$;
if $\theta>\pi/2$, then $r(C)=1$ and (i) is trivial.

For (ii), write $\Gamma=\{x\in\Sphere^d:\langle z,x\rangle=\alpha\}$ and set
$\delta=\sqrt{1-\alpha^2}$.  The section $\Gamma\cap H$ is nonempty only for
$|t|\le\delta$, and its squared radius is
\[
 \frac{\delta^2-t^2}{1-t^2}.
\]
For $0<a<1$, requiring this radius to be at most $a$ restricts $t$ to the two
ends of $[-\delta,\delta]$.  These end intervals have total length at most
$2a$: if $\delta>a$, their inner endpoints have absolute value
\[
 \sqrt{\frac{\delta^2-a^2}{1-a^2}}\ge\delta-a,
\]
while if $\delta\le a$, the entire interval has length at most $2a$.  Applying
the density bound again proves (ii); the case $a\ge1$ is immediate.

For any $x\in\Sphere^d$, the vertices $v$ whose ball caps $C_v$ contain $x$
form a clique in $G$.  Since every vertex in a clique of size
$\ell$ has $1+\deg_G(v)\geq \ell$,
the sum $\sum_{v:\,x\in C_v}(1+\deg_G(v))^{-1}$ is at most one.
Integrating this pointwise bound over $\Sphere^d$ and using
\eqref{eq:area} yields
\[
 \sum_{v\text{ ball}}\frac{r(C_v)^d}{1+\deg_G(v)}\le4^d.
\]
Part~(i) bounds the crossing probability of $C_v$ by $2\sqrt d\,r(C_v)$.
H\"older's inequality converts the preceding sum into
\[
 \E[\text{number of crossing balls}]
 \le 2\sqrt d\sum_{v\text{ ball}} r(C_v)
 \le 8\sep(G).
\]

For a sphere $X_v$, set $a_v=4((1+\deg_G(v))/\sep(G))^{1/(d-1)}$,
as the ``short-crossing threshold'' in \eqref{eq:short}. With this value, part~(ii) bounds the probability of a short
crossing by $2\sqrt d\,a_v$.  Summing these probabilities and using the
definition of $\sep(G)$ shows that the expected number of short sphere
crossings is at most $8\sep(G)$.  The crossing ball caps and 
spheres with a short crossing therefore contribute at most $16\sep(G)$ objects in
expectation.
\end{proof}

%% file: correctness.tex
We now prove that, with constant probability, a trial of Algorithm~\ref{alg:one}
produces a $3/4$-balanced separator of the claimed size.

The following elementary cap fact will be used repeatedly: if two closed round caps in $\Sphere^d$, $d\ge2$, have disjoint boundaries, then either (1) they are disjoint, (2) one is contained in the interior of the other, or (3) their union is all of $\Sphere^d$.  Indeed, the boundary of each cap is connected and therefore lies entirely either in the interior of the other cap or in the interior of its opposite cap.

\begin{lemma}\label{lem:bal-cv}
    Fix $H$, $D$, and $I$ in Step~3 of Algorithm~\ref{alg:one}.  With probability greater than $99/100$, every chosen cap $C_v$ contains at most $2n/3$ representatives in its open interior.
\end{lemma}
\begin{proof}
Consider all candidate cap sides containing fewer than $n/3$ representatives.  Their inclusion-maximal members are pairwise disjoint: two such caps cannot cover $\Sphere^d$, so the cap fact above implies that they are disjoint or one contains the other; inclusion-maximality rules out proper containment between two different caps.  If a chosen $C_v$ contains more than $2n/3$ representatives in its open interior, its opposite closed cap belongs to this small family and contains at least $51$ of the $s_1=101$ orientation occurrences.  For a maximal cap containing $pn$ representatives, where $p<1/3$,
\[
 \frac p{100}>\bigl(2\sqrt{p(1-p)}\bigr)^{101}
 \ge\Prb[\operatorname{Bin}(101,p)\ge51].
\]
For the first inequality, the ratio to $p$ increases on $[0,1/3]$ and at $p=1/3$ equals
$3(2\sqrt2/3)^{101}<1/100$.  For the second, each upper-tail monomial is at most $[p(1-p)]^{101/2}$, and their binomial coefficients sum to at most $2^{101}$.  Summing over the disjoint maximal caps shows that the probability that some chosen cap $C_v$ contains more than $2n/3$ representatives in its open interior is below $1/100$.
\end{proof}

\begin{lemma}\label{lem:kv-samples}
Fix $H$, $D$, and $I$ in Step~4 of Algorithm~\ref{alg:one}. With probability greater than $1/25$, after sampling six vertices independently with replacement,
\begin{enumerate}[label=(\roman*),leftmargin=2em]
\item no $K_v$ of size at most $2n/3$ contains all six sampled vertices;
\item every $K_v$ of size greater than $3n/4$ contains all six sampled vertices.
\end{enumerate}
\end{lemma}

\begin{proof}
Fix the outcome of the $s_1$-vertex sample from Step~3.  This fixes the chosen
caps $C_v$ and, consequently, the priority order on $I$.  If
$\prio(u)>\prio(v)$, then the vertex-deleted graph used to define $K_v$ is an
induced subgraph of the graph used to define $K_u$.  The connected components
$K_v$ therefore form a laminar family: for any $u,v\in I$, the sets $K_u$ and
$K_v$ are disjoint or one contains the other.

The inclusion-maximal sets among $\{K_v: v\in I,\ |K_v|\le 2n/3\}$ are
pairwise disjoint.
Let $p_1,\ldots,p_t\le2/3$ be the fractions of $V(G)$ that they contain,
so $\sum_ip_i\le1$.
Every $K_v$ of size at most $2n/3$ lies in one of them,
so the probability that some such $K_v$ contains all six sampled vertices is
at most
\[
 \sum_{i=1}^t p_i^6
 \le \left(\frac23\right)^5\sum_{i=1}^t p_i
 \le \left(\frac23\right)^5.
\]

Any two sets $K_v$ of size greater than $3n/4$ intersect and, by laminarity,
one must contain the other.  Thus these sets are ordered by inclusion.  If
they exist, let $K_{v_0}$ be the smallest of them.  The probability that all
six sampled vertices belong to $K_{v_0}$ is
\[
 \left(\frac{|K_{v_0}|}{n}\right)^6>\left(\frac34\right)^6.
\]
Whenever this occurs, all six sampled vertices belong to every $K_v$ of size
greater than $3n/4$.  If no such $K_v$ exists, property~(ii) holds
automatically.  Therefore properties~(i) and~(ii) hold simultaneously with
probability at least
\[
 \left(\frac34\right)^6-\left(\frac23\right)^5>\frac1{25}.
\]
\end{proof}

The samples in Steps~3 and~4 are independent,
so by a union bound the properties of \cref{lem:bal-cv,lem:kv-samples} hold
simultaneously with probability greater than $1/25-1/100=3/100$.
We now show that they imply the balance and size checked in Step~5.

\begin{lemma}\label{lem:structure}
Under the properties of \cref{lem:bal-cv} and \cref{lem:kv-samples}, the set $Z=D\cup N[J]$ is $3/4$-balanced and
\[
 |N[J]|\le\sep(G).
\]
The candidate spheres indexed by $J$ are pairwise disjoint.
\end{lemma}

\begin{proof}
For each $v\in I$, let $C_v'$ denote the closed cap bounded by $X_v$ that was
not chosen as $C_v$.  By the rule in Step~3, $C_v'$ contains
representatives of more than half of the $s_1$ sampled vertices.  Therefore,
for any $u,v\in I$, the caps $C_u'$ and $C_v'$ contain a common sampled
representative and hence intersect.  If $C_u\cup C_v=\Sphere^d$, then $C_u'$
and $C_v'$ would be disjoint, which is impossible.  Moreover, $X_u$ and $X_v$
are disjoint because $I$ is an independent set.  The cap fact above therefore
implies that $C_u$ and $C_v$ are either disjoint or one contains the other.

Suppose $C_v\subsetneq C_u$.  Proper containment implies that $u$ has larger angular radius and hence higher priority.  The graph defining $K_v$ deletes $N[u]$.  Every object represented along a path in $K_v$ is connected, and objects corresponding to consecutive vertices intersect; hence their union is connected.  Since the graph defining $K_v$ excludes $N[u]$, this union does not intersect $X_u$.  It contains $X_v\subseteq\operatorname{int}C_u$, so it must lie entirely within $\operatorname{int}C_u$.  Lemma~\ref{lem:bal-cv} therefore gives $|K_v|\le2n/3$.  By Lemma~\ref{lem:kv-samples}(i), $K_v$ does not contain all six sampled vertices, so $v\notin J$.  Consequently, no two caps indexed by $J$ are nested, and hence these caps are pairwise disjoint.

For $v\in J$, the cap $C_v\cap H\subseteq H\cong\Sphere^{d-1}$ has radius parameter at least $r_H(v)$.  These sections are disjoint.  By \eqref{eq:area} and the fact that candidates have long crossings,
\[
 \sum_{v\in J}\left(\frac{r_H(v)}4\right)^{d-1}\le1,
 \qquad
 1+\deg_G(v)<\sep(G)\left(\frac{r_H(v)}4\right)^{d-1}.
\]
Since $J$ is independent,
\[
 |N[J]|\le\sum_{v\in J}(1+\deg_G(v))\le\sep(G).
\]

Let $Q$ be a component of $G-Z$.  If none of the objects
corresponding to the vertices of $Q$ intersects $H$, then the union of these
objects is connected and lies entirely in one of the two components of
$\Sphere^d\setminus H$.  Consequently, all their representatives lie on the
same side of $H$, so $|Q|\le3n/4$.  Otherwise, let $x\in Q$ represent a
sphere with a long crossing of $H$; such a vertex exists because every
crossing ball and every sphere with a short crossing belongs to $D$.  By the
maximality of $I$, some vertex of $I$ lies in $N_G[x]$.  For every vertex $y\in Q$ with
$I\cap N_G[y]\ne\varnothing$, let $p(y)$ be the highest-priority vertex in
$I\cap N_G[y]$.  Choose $y$ so that $p(y)$ has the highest possible priority,
and set $v=p(y)$.  Since $y\notin N[J]$ and $v\in N_G[y]$, we have $v\notin J$;
as $I$ is independent and disjoint from $D$, also $v\notin D\cup N[J]=Z$.  Since $v\in N_G[y]$ and $y\in Q$,
the vertex $v$ also belongs to $Q$.  By the choice of $y$, no vertex of $Q$ lies in the neighborhood of a
vertex $u\in I$ with $\prio(u)>\prio(v)$, so $Q\subseteq K_v$.  If
$|Q|>3n/4$, Lemma~\ref{lem:kv-samples}(ii) implies that all six sampled
vertices belong to $K_v$, forcing $v\in J$, a contradiction.
\end{proof}

It remains to answer the membership queries in \eqref{eq:J} in expected linear time.

\begin{lemma}\label{lem:msf}
Once $D$, $I$, and the candidate priorities are fixed, all six-occurrence tests $r\in K_v$ can be answered in expected $O(n+m)$ time, without sorting the priorities.
\end{lemma}

\begin{proof}
For each vertex $x\notin D$, define
\[
 \act(x):=\max\{\prio(u):u\in I,\ x\in N[u]\}.
\]
If no such vertex $u$ exists, assign $\act(x)$ a value below every priority.
Thus, $x$ is present in the graph defining $K_v$ exactly when
$\act(x)\le\prio(v)$.  We can compute all \emph{activation values} in $O(n+m)$ time
by scanning $N[u]$ for every $u\in I$.  Moreover, because $I$ is independent,
the only vertex of $I$ whose closed neighborhood contains $v\in I$ is $v$
itself, and hence $\act(v)=\prio(v)$.

Give every edge $xy$ of $G-D$ the key
$w(xy)=\max\{\act(x),\act(y)\}$.  For a fixed $v\in I$, consider the subgraph
of $G-D$ induced by the vertices $x$ satisfying
$\act(x)\le\prio(v)$.  By the preceding paragraph, this induced subgraph is
exactly the vertex-deleted graph in \eqref{eq:Kv}.  Moreover, an edge $xy$
belongs to this subgraph exactly when $w(xy)\le\prio(v)$.  Compute a minimum spanning forest
$F$ of $G-D$ with these edge keys using the expected linear-time comparison
algorithm of Karger, Klein, and Tarjan~\cite{karger1995randomized}, which takes expected
$O(n+m)$ time.  A standard bottleneck
property says that two vertices are connected by edges of key at most
$\lambda$ exactly when their path in $F$ exists and has no edge of key greater
than $\lambda$: delete a heaviest forest-path edge and apply the cut property.

For each of the six sampled occurrences $r\notin D$, root its tree of $F$ and record the maximum edge key on the path to every vertex.  Then
\[
 r\in K_v\iff r,v\text{ lie in one tree and }
 \max\!\left\{\act(r),\max_{e\in P_F(r,v)}w(e)\right\}\le\prio(v).
\]
An occurrence in $D$ belongs to no $K_v$.  Six forest traversals and all candidate checks take $O(n)$ additional time.
\end{proof}

By \cref{lem:geom} and Markov's inequality,
$|D|>C_1\sep(G)$ with probability at most $16/C_1$,
so for a sufficiently large constant $C_1$,
Steps~1 and~2 succeed together with constant probability
(\cref{lem:roundcut}).
Combining these bounds,
with constant probability a trial constructs $J$ in expected $O(n+m)$ time,
and the set $Z$ satisfies $|Z|\le(C_1+1)\sep(G)$ and is $3/4$-balanced.

%% file: lowerbounds.tex
We now prove \cref{thm:lower-bound}, which we restate here.

\restatetheorem{thm:lower-bound}

The following proposition is an immediate consequence of a claim of
Feige, Hajiaghayi, and Lee~\cite[Claim~4.3(1)]{feige2008improved}.

\begin{proposition}\label{prop:fhl}
For every $d\geq2$,
there is a set of $n_0$ unit balls in $\RR^d$,
with $n_0^{1/d}=\Theta(d)$,
whose centers are at least a distance of $1/5$ apart,
such that every $3/4$-balanced vertex separator of their intersection graph
has at least $c_0n_0/\sqrt d$ vertices,
for a universal constant $c_0>0$.
\end{proposition}

\begin{figure}[tbp]
\centering
\resizebox{0.3\linewidth}{!}{\input{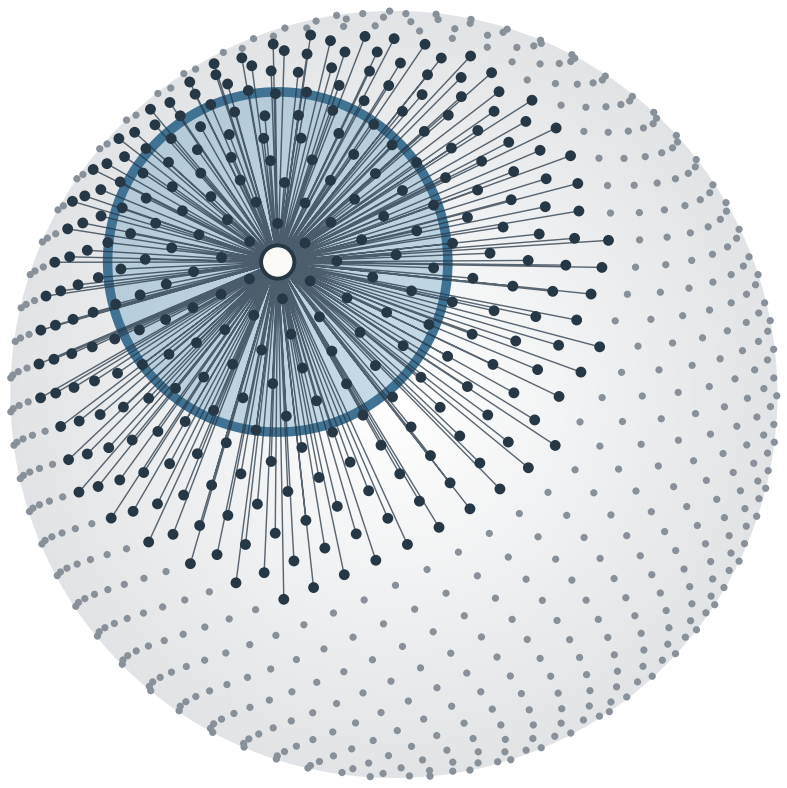}}
\caption{The configuration of \cref{prop:fhl}, drawn for $d=3$:
unit balls spread evenly over a sphere of radius $\Theta(d)$
with centers $1/5$ apart.
One ball is drawn to scale.}
\label{fig:lower-bound}
\end{figure}

They take an $\varepsilon$-net of $\Sphere^{d-1}$ with
$\varepsilon=\Theta(1/d)$
and join two points when they are at distance at most $10\varepsilon$.
Multiplying every point by $1/(5\varepsilon)$ puts the points on a sphere of
radius $\Theta(d)$, at least $1/5$ apart,
and turns the threshold $10\varepsilon$ into $2$ (\cref{fig:lower-bound}).
Their bound on the sparsity of vertex cuts implies the bound on separators.

\begin{proof}[Proof of \cref{thm:lower-bound}]
Let $G_0$ be the intersection graph of the balls in \cref{prop:fhl}.
For an integer $t\geq1$,
let $G$ be the intersection graph of these balls,
duplicated $t$ times,
so $G$ has $n:=tn_0$ vertices.
While we defined $G$ using balls,
we get the same graph if we replace each ball by its boundary sphere,
since for $d\geq2$,
two unit spheres, like two unit balls,
intersect exactly when their centers are at distance at most $2$.
Hence $G$ has both an equal-radius ball and an equal-radius sphere
representation.

Let $Z$ be a $2/3$-balanced separator of $G$.
We show that $|Z|=\Omega(n/\sqrt d)$.
Let $Z_0$ be the set of vertices of $G_0$ all of whose copies lie in $Z$.
Every vertex of $G_0-Z_0$ has a copy outside $Z$,
and copies of equal or adjacent vertices are adjacent.
Therefore,
for each component $K$ of $G_0-Z_0$,
the copies of the vertices of $K$ outside $Z$ lie in one connected component
of $G-Z$,
which has at least $t|K|-|Z|$ vertices.
Hence $|K|\leq2n_0/3+|Z|/t$.
If $|Z|\geq n/12$, we are done.
Otherwise $|K|<2n_0/3+n_0/12=3n_0/4$,
so $Z_0$ is a $3/4$-balanced separator of $G_0$,
and \cref{prop:fhl} gives $|Z|\geq t|Z_0|\geq c_0n/\sqrt d$.

It remains to show that $\sep(G)$ and $\sqrt d\,m^{1/d}n^{1-2/d}$ are
$O(n/\sqrt d)$.
Both are bounded in terms of the maximum degree of $G$,
which we bound by a packing argument.
Let $v$ be a vertex of $G_0$,
and let $x$ be the center of its ball.
The neighbors of $v$ are the other vertices whose balls have centers within
distance $2$ of $x$.
Since all centers are well separated,
small open balls around $x$ and around the centers of the neighbors' balls are
disjoint,
and they all lie in a ball around $x$ of radius slightly more than $2$.
Hence $1+\deg_{G_0}(v)$ is at most the ratio of the volume of this ball to
that of a small ball.
Since any two centers are at least $1/5$ apart by \cref{prop:fhl},
we can take the small balls to have radius $1/10$
and the larger ball to have radius $2+1/10$,
so $1+\deg_{G_0}(v)\leq\bigl((2+1/10)/(1/10)\bigr)^d=21^d$.
The neighbors of a copy of $v$ in $G$ are the other copies of $v$
and the copies of the neighbors of $v$,
so $\Delta:=\max_u\deg_G(u)$ satisfies $1+\Delta\leq21^dt$.
Since $2m\leq n\Delta$ and $n_0^{1/d}=\Theta(d)$,
the definition of $\sep(G)$ gives
\[
 \max\bigl\{\sep(G),\,\sqrt d\,m^{1/d}n^{1-2/d}\bigr\}
 \leq\sqrt d\,n^{1-1/d}(1+\Delta)^{1/d}
 \leq21\sqrt d\,n\,n_0^{-1/d}
 =O(n/\sqrt d).
\]
Since $|Z|=\Omega(n/\sqrt d)$ for every $2/3$-balanced separator $Z$ of $G$,
this proves the theorem.
\end{proof}

%% file: acknowledgements.tex
Large language models were used heavily for this project.
Our initial approach was human-devised, and in fact inspired by a spectral approach
(our algorithm is loosely related to one presented by Kwok, Lau, and Tung~\cite{kwok2025cheeger} for rounding an SDP).
However, the highly general form we have presented here was suggested by GPT 5.6-sol ``pro''.
Much of the writing was assisted using GPT-6 and Claude Opus 5.5.
However,
no part of the paper was written autonomously, and we take full responsibility for the entirety of the work.